\documentclass[aps,prl,nopacs,twocolumn]{revtex4-2}
\usepackage{graphicx}
\usepackage{subfig}
\usepackage{tabularx}
\usepackage{bm}
\usepackage{amsmath}
\usepackage{esvect}

\usepackage{booktabs}
\usepackage{capt-of}

\providecommand{\ket}[1]{\lvert #1 \rangle}

\providecommand{\be}{\begin{equation}}
\providecommand{\ee}{\end{equation}}
\providecommand{\ba}{\begin{eqnarray}}
\providecommand{\ea}{\end{eqnarray}}

\newcommand{\rket}[1]{\left|#1\right)}
\newcommand{\rbra}[1]{\left(#1\right|}
\usepackage{mathbbol}

\usepackage{tikz}
\usepackage{amsfonts,amssymb}
\usepackage{dsfont}
\usepackage{physics}
\usepackage{tocvsec2}

\usepackage{graphicx}
\usepackage{subfig}
\usepackage{tabularx}
\usepackage{bm}
\usepackage{amsmath}
\usepackage{esvect}

\usepackage{siunitx}
\usepackage{hyperref}
\usepackage[capitalize]{cleveref}

\providecommand{\ket}[1]{\lvert #1 \rangle}

\providecommand{\be}{\begin{equation}}
\providecommand{\ee}{\end{equation}}
\providecommand{\ba}{\begin{eqnarray}}
\providecommand{\ea}{\end{eqnarray}}
\usepackage{amsfonts,amssymb}
\usepackage{dsfont}
\usepackage{physics}
\usepackage{tocvsec2}

\hypersetup{colorlinks=true,linkcolor=blue,citecolor = blue, urlcolor=black}
\newcommand{\beq}{\begin{equation}}
\newcommand{\eeq}{\end{equation}}

\usepackage{appendix}

\begin{document}

\title{Witnessing particle entanglement through continuous-variable mode correlations}

\author{Tan Viet Nguyen$^{1}$}
\author{Giacomo Boschi$^{1}$}
\author{Eloi Descamps$^{1,2}$}
\author{ Arne Keller$^{1,3}$}
\author{Pérola Milman$^{1}$ }
\email{corresponding author: perola.milman@u-paris.fr}

\affiliation{$^{1}$Université Paris Cité, CNRS, Laboratoire Matériaux et Phénomènes Quantiques, 75013 Paris, France}
\affiliation{$^{2}$Télécom Paris-LTCI, Institut Polytechnique de Paris, 19 Place Marguerite Perey, 91120 Palaiseau, France}
\affiliation{$^{3}$Département de Physique, Université Paris-Saclay, 91405 Orsay Cedex, France}

\begin{abstract}
The identification and operational significance of entanglement in systems of identical particles remain fundamental questions in quantum physics. For bosons, two physically distinct notions coexist: mode entanglement and particle entanglement. Their relationship remains incompletely understood, especially within the continuous-variable framework, where entanglement is conventionally characterized through mode correlations. Here, by explicitly incorporating the quantum phase reference within a superselection-rule-compliant framework, we demonstrate that distinct particle- and mode-separability inequalities converge to identical entanglement criteria in the continuous-variable limit. We derive necessary and sufficient conditions for the convergence of the underlying moments and show that the resulting asymptotic equivalence extends beyond second-order criteria. Crucially, particle entanglement can thus be directly certified through conventional quadrature measurements, even in systems with indefinite photon number, without resorting to extraction protocols or postselection. By revealing how the quantum phase reference connects distinct notions of entanglement, our work brings particle entanglement within the operational framework of continuous-variables, opening new avenues for its use as a quantum resource.
 \end{abstract}
\vskip2pc

\maketitle

Entanglement is a central property in quantum mechanics, underpinning both fundamental tests of quantum theory \cite{Bell:1964, Aspect:1982, Clauser:1969} and applications in quantum information and metrology \cite{Ekert:1991,Bennett:1993, Maccone:2013}. Its characterization, however, depends crucially on how a quantum system is partitioned into subsystems \cite{Zanardi:2004, Barnum:2004, Vanrietvelde:2025, Spalvieri:2026, Friis:2013, Goldberg:2024, Goldberg:2022a, Schiffer:2026}. While distinguishable particles provide a natural partition into individually addressable constituents, indistinguishability and exchange symmetry fundamentally alter this picture. Consequently, in bosonic systems, two distinct notions emerge: mode entanglement, defined with respect to a partition of the field into distinct degrees of freedom, and particle entanglement, defined through the correlations of identical particles arising from symmetrization (see End Matter). Modes, and consequently mode entanglement, are often associated with experimentally accessible physical properties, such as propagation direction, internal atomic states, frequency or optical polarizations, whereas the physical signatures and operational relevance of particle entanglement have long been debated \cite{Tichy:2013, Tichy:2011, Benatti:2020, Dalton:2017a, Dalton:2017b, Braun:2018, Shi:2003, Killoran:2014, Morris:2020, Wasak:2014, Wasak:2018, Sperling:2023, Toth:2009}. Understanding the relationship between these notions, and identifying the experimentally accessible signatures and resources associated with particle entanglement, therefore remains a central problem.

Recent advances have established particle entanglement as a resource for quantum-enhanced metrology \cite{Morris:2020, DEMKOWICZDOBRZANSKI:2015, Braun:2018, Saharyan:2026} and demonstrated that operationally accessible mode entanglement can be extracted from particle-entangled states through separability preserving operations \cite{Morris:2020, Killoran:2014, Descamps:2024}. Its role in many-body interference has also been investigated \cite{Dittel:2021}, alongside extensive developments in the entanglement theory of symmetric many-particle states \cite{Bastin:2009, Stockton:2003, Augusiak:2012, Mathonet:2010, Martin:2010, Markham:2011, Lyons:2011, Ribeiro:2011, Aulbach:2010, Eckert:2002, Baguette:2017a, Sasaki:2013, Schuch:2004}. In such systems, collective observables, particularly through spin-squeezing inequalities, provide powerful tools for witnessing particle entanglement \cite{Sorensen:2001b, Sorensen:2001c, Toth:2009, Korbicz:2005, Fadel:2020, Toth:2007, Hyllus:2010, Hyllus:2012}. However, most developments in particle-entanglement detection concern systems of massive particles, and the modes entering the collective observables are generally treated on an equal footing, without reference to a limiting continuous-variable description.

In continuous-variable (CV) quantum information, bosonic fields are usually characterized through quadrature observables, and pure states may have indefinite photon number. Entanglement is conventionally described in terms of correlations between field modes, with several distinct forms of modal correlations identified \cite{Lachman:2026, Sperling:2019, Held:2026, Adesso:2007}. Despite established connections between particle entanglement and optical nonclassicality \cite{Morris:2020, Killoran:2016, Killoran:2014, Tasgin:2020a, Tasgin:2017, Moulonguet:2026}, how the CV formalism captures or obscures the physical distinction between particle and mode entanglement remains largely unexplored. Addressing this question is central to understanding the structure of quantum correlations in bosonic fields and to accessing particle entanglement as a resource for CV quantum information and communication.

In this Letter, we demonstrate that conventional CV entanglement criteria, originally formulated to detect entanglement between field modes, can directly certify entanglement among identical particles, even for states with indefinite total photon number. To establish this result, we develop a rigorous superselection-rule-compliant (SSRC) framework, extending the controlled limiting procedure of Ref.~\cite{Moulonguet:2026} to expectation values of observables and establishing necessary and sufficient conditions for the convergence of CV moments and entanglement witnesses. We find that particle separability and mode separability between laboratories, although characterized by distinct inequalities within the SSRC framework, give rise to identical entanglement criteria in the CV limit. This correspondence extends beyond second-order moments and provides a systematic route to particle-entanglement detection through conventional CV measurements, without extraction protocols or postselection.

{\it CV entanglement criteria:} We first consider, for simplicity, a particular form of the
CV mode entanglement criterion introduced by Duan {\it et al.}
in \cite{Duan:2000},
\begin{equation}\label{eq:duan}
W_C=\Delta^2(\hat x_1+\hat x_2)
+\Delta^2(\hat p_1-\hat p_2)\geq 2.
\end{equation}
Here, $\hat x_j$ and $\hat p_j$ denote the conjugate
quadratures of mode $j$, satisfying
$[\hat x_j,\hat p_k]=i\delta_{jk}$, $j,k\in\{1,2\}$.
This inequality follows from the uncertainty relations
obeyed by a positive partially transposed covariance
matrix~\cite{Peres:1996,Horodecki:1996,Simon:2000}, where partial
transposition acts on one of the two modes ($1$ or $2$) defining
the bipartition \cite{Simon:2000}. Its violation therefore witnesses
entanglement across the {\it mode} bipartition $(1|2)$.
A suitably optimized criterion as \eqref{eq:duan} \footnote{{T}he inequality in Eq.~(1) corresponds to
    the choice $a=1$ in the generalized Duan criterion,
    $\Delta^2(a\hat x_1+a^{-1}\hat x_2)
    +\Delta^2(a\hat p_1-a^{-1}\hat p_2)
    \geq a^2+a^{-2}$, with $a>0$.
    With suitable optimization over local quadrature
    transformations, the criterion is necessary and
    sufficient for separability of two-mode Gaussian
    states. For the purposes of the present paper, it is sufficient to use the $a=1$ inequality only
    as a witness of entanglement.} is necessary
and sufficient for separability of two-mode Gaussian
states \cite{Simon:2000}. Necessary and sufficient separability criteria for higher moments based on the partial transposition of modes were established in \cite{Shchukin:2005, Schukin:2006}, and they will be further discussed at the end of this Letter and in the Supplementary Material \cite{SM}.

{\it Quantum phase references:} The inequality in Eq.~\eqref{eq:duan} is conventionally formulated within the CV description, which implicitly assumes a phase reference. This reference defines the quadrature observables (such as $\hat x$ and $\hat p$) and determines the relative phases between the Fock components of a general single-mode pure state, $\ket{\psi}_C=\sum_{n=0}^{\infty}c_n\ket{n}_k$. Alternatively, the phase reference can be treated explicitly as a quantum system and incorporated into the state description as a physical resource \cite{Bartlett:2006, Bartlett:2007, Schuch:2004,Sanders:2003b, Descamps:2026a,Ashhab:2007, Molmer:1997}. The resulting SSRC representation has a fixed total particle number and takes the form
\begin{equation}\label{SSRC}
\ket{\psi}_S=\sum_{n=0}^{N}c_{n,N}\ket{n}_k\ket{N-n}_j,
\end{equation}
where $k$ and $j$ denote distinct, nonoverlapping modes, with $j$ serving as the phase reference, and the coefficients $c_{n,N}$ may depend on the total particle number $N$ \footnote{{I}n Ref.~\cite{Ferris:2008}, the phase
  reference was treated quantum mechanically rather
  than assumed to be in a coherent state. 
  Connections with Ref.~\cite{Ferris:2008}
  are discussed later in this Letter.}.

For fixed $N$, the SSRC states belong to the $(N+1)$-dimensional Hilbert space $\mathcal{H}_{N+1}$. The basis states $\ket{n}_k\ket{N-n}_j$ $(n=0,..,N)$ in Eq.~\eqref{SSRC} can be identified with angular-momentum eigenstates through the Jordan–Schwinger representation, with $\hat J_z^{(k,j)}=(\hat a_k^\dagger\hat a_k-\hat a_j^\dagger\hat a_j)/2$, $\hat J_x^{(k,j)}=(\hat a_k^\dagger\hat a_j+\hat a_j^\dagger\hat a_k)/2$, and $\hat J_y^{(k,j)}=(\hat a_k^\dagger\hat a_j-\hat a_j^\dagger\hat a_k)/(2i)$. As established in Ref.~\cite{Moulonguet:2026}, the CV description is recovered from the SSRC framework (Eq.~\eqref{SSRC}) through a controlled limiting procedure. Specifically, any normalizable CV state $\ket{\psi}_C$ can be arbitrarily well approximated by some finite-dimensional SSRC state $\ket{\psi}_S\simeq\sum_{n=0}^{K}c_{n,N}\ket{n}_k\ket{N-n}_j\rightarrow\ket{\psi}_C$, in the limit $N,K\to\infty$ with $K/\sqrt{N}\to0$, provided the coefficients of $\ket{\psi}_S$ converge to their CV counterparts. This correspondence extends to multimode states, as summarized in the End Matter.

The correspondence between the CV and SSRC
representations introduced above can be extended
to multimode states in different ways.
For a two-mode CV state
$\ket{\psi_2}_C=\sum_{n,m=0}^{\infty}
c_{nm}\ket{n}_1\ket{m}_2$,
one can either introduce a common quantum phase
reference for both signal modes or associate
a separate phase reference with each of them. In the former case, we obtain the three mode SSRC
state
$\ket{\Psi_K^{(3)}}=\sum_{n,m=0}^{K}
c_{nm}^{(N)}\ket{n}_1\ket{m}_2
\ket{N-n-m}_3$,
where mode $3$ serves as the reference for
both signal modes.
In the latter case, we obtain the four-mode
state
$\ket{\Psi_K^{(4)}}=\sum_{n,m=0}^{K}
c_{nm}^{(N)}\ket{n}_1\ket{m}_2
\ket{N-n}_3\ket{N-m}_4$,
describing two distinct laboratories:
$(1,3)$, comprising signal mode $1$ and
reference mode $3$, and $(2,4)$, comprising
signal mode $2$ and reference mode $4$.
For simplicity, we take the total particle
number in each laboratory to be $N$. Despite their distinct physical configurations,
both SSRC states converge to the same
two-mode CV state $\ket{\psi_2}_C$ upon
appropriately choosing the coefficients
$c_{nm}^{(N)}$ and taking the limit
$N,K\to\infty$ with $K/\sqrt{N}\to0$
(see End Matter).


{\it Convergence of expectation values:} The nonuniqueness of the SSRC counterpart of CV states can have consequences when considering expectation values of observables, particularly combinations of moments such as in Eq.~\eqref{eq:duan}. To illustrate this point, we consider two SSRC states (taking $N$ even), that converge to a same single mode CV state, the vacuum $\ket{0}_k$. They are 
$\ket{\Psi_A^{(N)}}=
\sqrt{1-1/\sqrt{N}}\ket{0}_k\ket{N}_j
+N^{-1/4}\ket{N/2}_k\ket{N/2}_j$
and $\ket{\Psi_B^{(N)}}=\ket{0}_k\ket{N}_j$, and 
$\|\ket{\Psi_A^{(N)}}-\ket{\Psi_B^{(N)}}\|
=O(N^{-1/4})\to 0$ when $N\to \infty$.
Nevertheless, their signal populations satisfy
$\langle\hat n_k\rangle_A=\sqrt{N}/2 \to\infty$ when $N\to \infty$, and
$\langle\hat n_k\rangle_B=0$, $\hat n_k=\hat a_k^{\dagger}\hat a_k$. Thus, SSRC--CV state convergence does not guarantee
convergence of the signal energy, the second moments
of the associated collective observables, or the
entanglement witness, even when the limiting CV
state has finite energy.

A sufficient condition for convergence of the relevant second-order moments is that the signal energy of the SSRC states converges to the finite energy of the limiting CV state. This condition excludes states such as $\ket{\Psi_A^{(N)}}$ above.
We establish necessary and sufficient conditions
for the latter in the Supplementary   Material~\cite{SM}
and focus here on the sufficient energy-convergence
condition.

\textit{Particle entanglement witness:} We first consider the SSRC three-mode configuration (states in the form $\ket{\Psi_K^{(3)}}$), and define adapted SSRC entanglement witnesses that converge to $W_C$. Defining $\hat X_{j,N}=\sqrt{2/N}\,\hat J_x^{(j,3)}$ and
$\hat P_{j,N}=-\sqrt{2/N}\,\hat J_y^{(j,3)}$,
$j=1,2$, we obtain the SSRC counterparts
of the quadratures appearing in Eq.~\eqref{eq:duan}.
Their commutation relations are
$[\hat X_{j,N},\hat P_{j,N}]
=i\left(1-\frac{\hat n_1+\hat n_2+\hat n_j}{N}\right)$.
We see that the expectation value of this commutator 
approaches $i$ for for any sequence of SSRC states (as $\ket{\Psi_K^{(3)}}$) converging
to a normalized CV state

In addition, under the
energy-convergence condition, the variances of
their linear combinations converge to those of
the corresponding CV quadrature combinations.
Indeed, we obtain
$W_N^{(3)}=\Delta^2(\hat X_{1,N}+\hat X_{2,N})
+\Delta^2(\hat P_{1,N}-\hat P_{2,N})\to W_C$
as $N\to\infty$ (see Supplementary   Material~\cite{SM}),
thus establishing $W_N^{(3)}$ as a possible SSRC
counterpart of $W_C$. 
Defining $\hat S_x=\hat X_{1,N}+\hat X_{2,N}$
and $\hat S_y=\hat P_{1,N}-\hat P_{2,N}$,
we recognize in
$W_N^{(3)}=\Delta^2\hat S_x+\Delta^2\hat S_y$
the structure of planar spin-squeezing witnesses
\cite{He:2011}, used to detect particle entanglement
in collective-spin systems
\cite{Hofmann:2003,Hillery:2006}.
Previous connections between collective-spin
observables and CV criteria have been established
in Refs.~\cite{Tasgin:2017,Tasgin:2020a,Griffet:2023}.
In particular, Ref.~\cite{Griffet:2023} expresses
CV mode-entanglement witnesses in the form \eqref{eq:duan} in terms of
multimode spin observables involving the signal modes $1$ and $2$ uniquely.
Here, instead, we explicitly incorporate the
physical quantum phase reference (mode $3$) into the
collective observables and investigate their CV limit.
As we will see below, the inclusion of mode $3$ is essential for recovering, in the CV
limit, moments involving non-number-conserving
signal operators from total-number-conserving observables,
while allowing us to address particle separability
of the complete multimode system.

The correspondence between collective-spin-like
observables in the SSRC description and CV quadratures,
under the appropriate convergence conditions,
does not, however, by itself imply a correspondence
between entanglement criteria.
The latter also requires considering the associated
separability bounds, which depend on the physical
notion of separability.
The SSRC framework allows us to address particle
and mode separability independently.
As we show below, physically distinct
separability inequalities can converge to the same
CV entanglement criterion.
To establish this correspondence, we first derive
the particle-separability bound for $W_N^{(3)}$
and examine its CV limit.

To this end, we minimize $W_N^{(3)}$ over pure
particle-separable states of the form
$\ket{N}_{a,b,c}=(a\hat a_1^\dagger+b\hat a_2^\dagger+
c\hat a_3^\dagger)^N\ket{\emptyset}/\sqrt{N!}$,
with $|a|^2+|b|^2+|c|^2=1$ (see End Matter), which leads to the particle-separability bound
$W_N^{(3)}\geq B_{p,3}=7/16$. By concavity of the variance, this bound holds
for mixed particle-separable states
(see Supplementary   Material~\cite{SM} and
Table~\ref{Table}).
The normalization of the collective observables
renders this bound independent of $N$, and its
value coincides with the planar spin-squeezing
threshold for qutrits~\cite{He:2011}.
Since $W_N^{(3)}\to W_C$, $W_C<7/16$ certifies
particle entanglement for sufficiently large $N$.
Conventional CV quadrature measurements, originally
introduced to detect mode entanglement, thus allow
for direct certification of particle entanglement
in the complete signal--reference system, even
when the phase reference becomes implicit in the
CV description.

{\it Experimental certification:}  The general particle-separability bound $W_N^{(3)}\geq7/16$ can be violated by states with balanced populations in the three modes \cite{Hofmann:2003,He:2011}, a regime relevant to few-photon experiments \cite{Spagnolo:2013} and atomic systems \cite{Duan:2002}. Such states do not belong to the CV regime
considered here, in which the signal populations (modes $1$ and $2$) must become negligible compared with the
phase-reference population (mode $3$). 

In the CV regime, we consider, for instance, the SSRC state $\ket{S_2}_S=
\frac{1}{\sqrt{\mathcal N_N}}
\sum_{n=0}^{\lfloor N/2\rfloor}(-\lambda)^n
\ket{n}_1\ket{n}_2\ket{N-2n}_3$,
where
$\mathcal N_N=
\sum_{n=0}^{\lfloor N/2\rfloor}\lambda^{2n}$
and $\lambda=\tanh r$,
with $r$ the squeezing parameter

In the CV limit, this state converges to the two-mode squeezed vacuum $\ket{S_2}_C=\sqrt{1-\lambda^2}\sum_{n=0}^{\infty}(-\lambda)^n\ket{n}_1\ket{n}_2$ \cite{Descamps:2026a}, while the SSRC witness converges to its CV counterpart in Eq.~\eqref{eq:duan}. Together with the particle-separability bound derived above, these results provide a consistent framework for witnessing particle entanglement directly in the CV regime. Here, the CV witness takes the value $W_C=2e^{-2r}$, falling below the general particle-separability bound of $7/16$ for $r>\frac{1}{2}\ln(32/7)\simeq0.760$. Thus, conventional CV quadrature correlations and sufficiently strong two-mode squeezing directly certifies particle entanglement in the CV regime.

\begin{figure}[h!]
    \centering
    \includegraphics[width=\columnwidth]{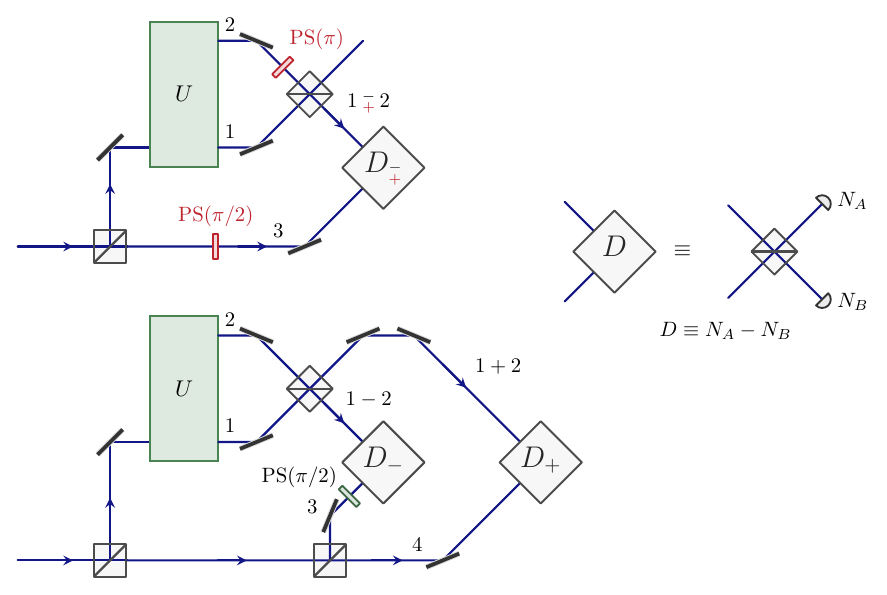}
    \caption{Experimental schemes for measuring the entanglement
    witnesses $W_N^{(3)}$ (top) and $W_N^{(4)}$ (bottom).
    The transformation $U$ prepares the two signal modes, which
    are subsequently mixed on a balanced beam splitter.
    In the three-mode configuration, the two quadrature
    combinations are measured successively using a common
    quantum phase reference (mode $3$), whereas in the
    four-mode configuration they can be measured simultaneously
    using two phase-reference modes ($3$ and $4$).
    PS denotes a phase shifter and HD denotes balanced homodyne
    detection, yielding the photon-number difference
    $D=N_A-N_B$. $D_{\pm}$ denotes that the signals have been combined with the same phase ($+$) or in opposite phase ($-$).
    In both configurations (top and botton), the witness is obtained as
    $W_N^{(k)}=[\Delta^2 D_++\Delta^2 D_-]/N$,
    with $k=3,4$ and $N=\langle\hat{\mathcal N}\rangle$
    ($N=\langle\hat{\mathcal N}\rangle/2$) for the
    three-mode (four-mode) configuration.  }
    \label{fig:homodyne}
\end{figure}

Measurements of $W_N^{(3)}$ can be implemented via homodyne detection, as illustrated in Fig.~\ref{fig:homodyne} of the End Matter. A phase-reference field is used to prepare a state of the form $\ket{\Psi_K^{(3)}}$ (such as $\ket{S_2}_S$), and signal modes $1$ and $2$ are mixed on a balanced beam splitter before homodyne detection. Alternatively, as commonly done in experiments, both outputs can be used to measure the two quadratures simultaneously by splitting the phase-reference mode on a second beam splitter, taken here to be balanced for simplicity (Fig.~\ref{fig:homodyne}, End Matter).

{\it The four mode configuration:} The previous configuration is a particular case of a four-mode set-up for which we should define new observables. We have then $\hat X_{j,N}=\sqrt{2/N}\,\hat J_x^{(j,j+2)}$ 
and $\hat P_{j,N}=-\sqrt{2/N}\,\hat J_y^{(j,j+2)}$, 
with $j=1,2$ labeling the signal modes and $j+2$ their 
respective phase-reference modes. This leads to $W_N^{(4)}=
    \Delta^2(\hat X_{1,N}+\hat X_{2,N})
    +\Delta^2(\hat P_{1,N}-\hat P_{2,N})$. Using similar conditions as for $W_N^{(3)}$, we can also show that $W_N^{(4)}\to W_C$ as $N\to\infty$ (details in the Supplementary Material \cite{SM}).

The four-mode configuration leads to a different
particle-separability bound. Starting from a pure four-mode 
particle-separable state,
    $\ket{2N}_{a,b,c,d}=
    \frac{(a\hat a_1^\dagger+b\hat a_2^\dagger
    +c\hat a_3^\dagger+d\hat a_4^\dagger)^{2N}}
    {\sqrt{(2N)!}}\ket{\emptyset}$,
we have $W_N^{(4)}\geq 2-4s+4s^2=B_{4}(s)$
where $s=\langle\hat n_1+\hat n_2\rangle/(2N)$ (see Supplementary Material \cite{SM}).

Making the dependence of the particle-separability bound on the relative signal population $s$ explicit allows us to distinguish different physical regimes. Minimizing $B_{4}(s)$ over all values of $s$, as done for $W_N^{(3)}$, yields the unrestricted particle-separability bound $W_N^{(4)}\geq B_{p,4}=1$. Thus, any measurement yielding $W_N^{(4)}<1$ - as, for instance,  the experimental configuration of Fig.~\ref{fig:homodyne} of End Matter, bottom - certifies particle entanglement. As in the three-mode configuration, this bound can be violated in the CV regime by two-mode squeezed states in the form $\ket{S_2}_C$: using again that $W_C=2e^{-2r}$, now particle entanglement is certified for $r>\frac{1}{2}\ln 2\simeq0.347$ in the CV limit.

However, since we are considering states in the CV limit, it is possible to restrict the relative signal population
$s$, which yields tighter particle-separability bounds. In the general case,
$B_3(s)=2-5s+4s^2$ and $B_4(s)=2-4s+4s^2$
(see Table~\ref{Table}).
Remarkably, in the limit of a dominant phase-reference
population ($s\to0$), both bounds converge to the
{\it mode}-separability bound of Eq.~\eqref{eq:duan}  (see Table~\ref{Table} in the End Matter).
Together with witness convergence, this establishes
the CV entanglement criterion as the limit of two
distinct particle-separability inequalities.
These bounds remain valid for statistical mixtures
of different particle-number sectors
(see Supplementary   Material~\cite{SM}).


Before discussing the physical implications of these results, we show that a third distinct separability bound, associated with a different notion of separability, can be derived for the witness $W_N^{(4)}$.

{\it Laboratory separability:} A four-mode state is
laboratory separable if it is separable with respect to
the partition $(1,3)|(2,4)$, {\it i.e.}, if it can be written as
$\rho_{\rm sep}^{(1,3)|(2,4)}
=\sum_\mu p_\mu
\rho_{(1,3)}^{(\mu)}\otimes\rho_{(2,4)}^{(\mu)}$,
where $p_\mu\geq0$, $\sum_\mu p_\mu=1$, and
$\rho_{(1,3)}^{(\mu)}$ and $\rho_{(2,4)}^{(\mu)}$
are local density operators. For such states, we obtain
the SSRC inequality
$W_N^{(4)}\geq
\frac{1}{N}
\left(
\left|\langle\hat n_3-\hat n_1\rangle\right|
+
\left|\langle\hat n_4-\hat n_2\rangle\right|
\right)=B_L$,
where, for states with indefinite total particle number,
$N=\langle\hat{\cal N}\rangle/2
=\sum_{k=1}^{4}\langle\hat n_k\rangle/2$ (see Supplementary Material \cite{SM}).

This inequality corresponds to the separability
criterion derived in Ref.~\cite{Ferris:2008}
for systems with quantum phase references.
We consider this laboratory-separability inequality
here to compare it with the physically distinct
particle-separability inequality derived above
for the same collective observables. Together with the convergence $W_N^{(4)}\to W_C$,
the limit $B_L\to2$ as $s\to0$ allows us to
recover Eq.~\eqref{eq:duan}, consistently with
the semiclassical limit of Ref.~\cite{Ferris:2008}.
Unlike the particle-separability bound,
minimizing $B_L$ over all mode populations
yields the trivial inequality $W_N^{(4)}\geq0$.

{\it Discussion:}
Laboratory separability provides an SSRC counterpart
to the mode separability underlying the CV inequality
\eqref{eq:duan}.
However, we have just shown that the same CV inequality
also emerges as the limit of a physically distinct
particle-separability inequality.
In the regime of dominant phase-reference populations,
$\langle\hat n_1\rangle\ll\langle\hat n_3\rangle$
and $\langle\hat n_2\rangle\ll\langle\hat n_4\rangle$,
we obtain $B_L=2-4s$ and $B_4(s)-B_L=4s^2$,
which vanishes only in the CV limit ($s\to0$).
Ramarkably, physically distinct separability inequalities
can converge to the same CV entanglement criterion.
In addition, our approach makes particle-entanglement
certification directly accessible through
conventional quantum-optical measurements,
such as homodyne detection
\cite{Gerke:2015,Gerke:2016,Shchukin:2005a}.
Central to revealing this dual origin of the CV
entanglement criterion is the explicit inclusion of
the quantum phase reference, which provides a physical
framework for independently addressing particle and
mode (laboratory) separability.

The role of the quantum phase reference can be further
illustrated through two examples.
For guidance, Table~\ref{Table} in the End Matter
summarizes the separability bounds derived above
and their CV limits.

First, consider a three-mode SSRC state
$\ket{\psi_2}_S=\sum_{n=0}^{N}c_n^{(N)}
\ket{0}_1\ket{n}_2\ket{N-n}_3$,
which converges to the single-mode CV state
$\sum_{n=0}^{\infty}c_n\ket{n}_2$.
The SSRC state is particle entangled unless
$\ket{\psi_2}_S=\ket{N}_{0,b,c}$, as defined above.
Since passive linear optical transformations
correspond to changes of the single-particle
mode basis, mixing signal modes $1$ and $2$
on a balanced beam splitter preserves particle
entanglement while potentially enabling its
certification through $W_N^{(3)}$.
Consider, for instance, the SSRC state
$\ket{\psi_2}_S=\ket{S_1}_S=
\sum_{n=0}^{\lfloor N/2\rfloor}
t_n\ket{0}_1\ket{2n}_2\ket{N-2n}_3$,
where
$t_n=\frac{1}{\sqrt{\mathcal M_N}}
\frac{\sqrt{(2n)!}}{2^n n!}(-\lambda)^n$,
with $\lambda=\tanh r$ and
$\mathcal M_N=\sum_{n=0}^{\lfloor N/2\rfloor}
\frac{(2n)!}{2^{2n}(n!)^2}\lambda^{2n}$.
Its CV limit is a single-mode squeezed vacuum.
After the beam splitter, we obtain
$W_N^{(3)}\to W_C=1+e^{-2r}<2$ for any $r>0$.
Since the population-dependent particle-separability
bound satisfies $B_3(s)\to2$, this violation
certifies both mode entanglement between the CV
signal modes and particle entanglement in the
underlying SSRC system.
In contrast, the general particle-separability
bound of $7/16$, which holds for arbitrary relative
populations of the signal and phase-reference modes,
cannot be violated in the CV limit by mixing any
single-mode input with vacuum on a balanced beam
splitter (see Supplementary Material \cite{SM}).
This example shows that particle entanglement
initially involving only one signal mode and the
quantum phase reference can be certified through
a violation of Eq.~\eqref{eq:duan} in the CV limit,
after a passive linear optical transformation
of the signal modes.

The role of the phase reference is equally important but manifests differently
when considering entanglement between laboratories.  Consider an initially laboratory-separable state $\ket{\Psi_K^{(4)}}=\ket{\Psi_K^{(1,3)}}\otimes\ket{\Psi_K^{(2,4)}}$ with fixed local particle numbers. Mixing only the signal modes $1$ and $2$ by a passive linear optical operation does not suffice to violate the laboratory-separability inequality $W_N^{(4)}\geq B_L$. Additionally mixing the reference modes $3$ and $4$, however, can enable such violations, {\it i.e.}, lead to $W_C<2$ in the CV limit (see Supplementary  Material~\cite{SM}). This illustrates, in the SSRC framework, the importance of the phase-reference configuration in witnessing entanglement between laboratories.

{\it Beyond second-order moments:} Entanglement criteria extend beyond second-order moments and bipartite configurations, both in collective-spin systems \cite{Devi:2007,BohnetWaldraff:2016} and in CV quantum optics \cite{VanLoock:2003,Toscano:2015}. Our framework can also be used to connect these approaches, and to extend particle-entanglement detection to higher-order CV criteria \cite{Garttner:2023,Agarwal:2005}, including those belonging to hierarchies characterizing nonpositivity of the partial transpose \cite{Shchukin:2005,Schukin:2006}. Following the same methodology as above, we derive
SSRC particle- and laboratory-separability inequalities
and establish the conditions for their convergence
to the same CV criteria
(see Supplementary   Material~\cite{SM}). Thus, the emergence of identical CV criteria from physically distinct separability inequalities extends beyond second-order moments.

{\it Conclusion:}  By explicitly incorporating the quantum phase reference within the SSRC framework, we have shown that two physically distinct notions of separability---particle separability and mode separability between laboratories---are characterized by different inequalities, yet give rise to identical entanglement criteria in the CV limit. Violations of moment-based inequalities, such as Eq.~\eqref{eq:duan} and higher-order criteria \cite{Shchukin:2005,Schukin:2006}, thus certify both particle and mode entanglement in this limit. To establish this correspondence, we have extended the results of Ref.~\cite{Moulonguet:2026} by deriving necessary and sufficient conditions for the convergence of the relevant moments and investigating the convergence of the associated separability bounds. Our framework provides experimentally accessible witnesses of particle entanglement, both within and beyond the CV regime, including in the presence of indefinite photon number. By enabling direct particle-entanglement certification through conventional CV measurements, including for Gaussian states, our results strengthen the connection between optical nonclassicality and particle entanglement, previously investigated in the context of single-mode non-Gaussian states \cite{Moulonguet:2026} and quantum-enhanced metrology \cite{Morris:2020,Saharyan:2026}. Natural extensions include nonlocality criteria \cite{Reid:1989,Paterek:2011}, nonclassicality witnesses \cite{Vogel:2014,Yadin:2018a}, and other entanglement criteria \cite{Adesso:2007,Walborn:2009,Lee:2023}. More broadly, our findings open new perspectives for accessing particle entanglement as a resource in bosonic quantum information.

{\it Acknowledgements:} We acknowledge funding from the France 2030 plan through project ANR-22-PETQ-0006 and from the ANR through project ANR-24-CE97-0003 (EQUIPPS). The authors used ChatGPT (OpenAI) to assist with the formulation and verification of mathematical derivations and with the language improvement of the manuscript. All mathematical statements, derivations, and conclusions were independently reviewed and verified by the authors, who take full responsibility for the scientific content of this work.

\section*{End Matter}

\subsection{Mode and particle entanglement}

For bosonic systems, two physically distinct notions of entanglement emerge from the subsystem structures associated with first and second quantization. Particle separability is defined with respect to the single-particle tensor-product structure, with pure particle-separable states of $N$ bosons taking the form $\rket{\phi}^{\otimes N}$, where we introduce the notation $\rket{\phi}$ and $\rbra{\phi}$ to denote particle states in first quantization. Mode separability, by contrast, refers to a tensor-product decomposition of the Fock space associated with a partition of the field modes. Neither notion of entanglement implies the other.

To illustrate this, we consider two bosons occupying two orthogonal modes $a$ and $b$, with one particle in each mode. In the occupation-number representation, the state reads $\ket{1}_a\ket{1}_b=\hat a^\dagger\hat b^\dagger\ket{\emptyset}$, where $\ket{\emptyset}$ denotes the vacuum state. In the first-quantized representation, the same state reads
\begin{equation}\label{ex}
\ket{1}_a\ket{1}_b
=\frac{1}{\sqrt{2}}\left(
\rket{a}_1\rket{b}_2+\rket{b}_1\rket{a}_2
\right),
\end{equation}
where the subscripts on the r.h.s. of Eq. \eqref{ex} label the single-particle Hilbert spaces and $\rket{a(b)}_k$ is the $k$-th particle state. The state above is clearly separable with respect to the mode partition $(a|b)$, but it is entangled with respect to the particles. In this example, particle entanglement arises solely from the symmetrization requirement. 
By contrast, a state in which both bosons occupy the
same single-particle state
$\rket{\phi}=\cos(\theta/2)\rket{a}
+e^{i\varphi}\sin(\theta/2)\rket{b}$
is given by $\rket{\phi}_1\rket{\phi}_2=\ket{2}_{\phi}$
and is therefore particle separable. However, this state
is generally mode entangled with respect to the partition
into modes $a$ and $b$. Indeed, expanding the state in the
occupation-number basis yields
\begin{equation}
\begin{split}
\ket{2}_{\phi}={}&
\cos^2(\theta/2)\ket{2}_a\ket{0}_b\\
&+\frac{e^{i\varphi}\sin\theta}{\sqrt{2}}
\ket{1}_a\ket{1}_b\\
&+e^{2i\varphi}\sin^2(\theta/2)\ket{0}_a\ket{2}_b,
\end{split}
\end{equation}
which cannot be factorized into a product of states of
modes $a$ and $b$ for $0<\theta<\pi$.
These two examples illustrate that neither particle
entanglement nor mode entanglement implies the other.
Furthermore, while mode entanglement depends on the
choice of mode partition, particle entanglement is
invariant under changes of the single-particle mode basis.

More generally, a pure state of $N$ bosons is particle separable if and only if all particles occupy the same single-particle state, {\it i.e.}, $\rket{\psi}=\rket{\phi}^{\otimes N}$. Mixed particle-separable states are then defined as convex mixtures of such states. This definition can be generalized to states with indefinite total particle number by requiring particle separability within each occupied particle-number sector \cite{Morris:2020}. Such states can arise, for instance, when a quantum
phase reference is traced out, a situation commonly
encountered in quantum optical experiments
\cite{Bartlett:2006,Molmer:1997}
(see also Supplementary   Material~\cite{SM}). Alternative notions of entanglement for indistinguishable particles have been investigated \cite{Reusch:2015, Wiseman:2003, Vaccaro:2003}.

\subsection{SSRC to CV state convergence}

We present the multimode extension of the convergence
theorem of Ref.~\cite{Moulonguet:2026}.
Consider normalized SSRC states
\begin{equation}
\ket{\Psi_N}=\sum_{n=0}^{N}c_n^{(N)}\ket{n}_1\ket{N-n}_2.
\end{equation}
A normalized CV limit
$\ket{\psi}_C=\sum_{n=0}^{\infty}c_n\ket{n}_1$
exists in the state-norm sense if and only if
\begin{equation}
\begin{gathered}
c_n^{(N)}\rightarrow c_n
\quad\text{for every fixed }n,\\
\lim_{K\to\infty}\lim_{N\to\infty}
\sum_{n>K}|c_n^{(N)}|^2=0.
\end{gathered}
\label{eq:state_convergence}
\end{equation}
Equivalently, the second condition can be expressed
as the existence of a sequence of cutoffs $K_N\to\infty$,
with $K_N/\sqrt{N}\to0$, such that
\begin{equation}
\sum_{n>K_N}|c_n^{(N)}|^2\rightarrow0.
\end{equation}
Conversely, for every normalized CV state there exist SSRC states satisfying these conditions.

{\it Multimode extension:} For an arbitrary two-mode CV state $\ket{\psi}_C=\sum_{n,m\geq0}c_{nm}\ket{n}_1\ket{m}_2$, the same conditions apply to the joint Fock coefficients. In the four mode configuration with separate phase references we have
\begin{equation}
\ket{n}_1\ket{m}_2\mapsto
\ket{n}_1\ket{m}_2\ket{N-n}_3\ket{N-m}_4.
\end{equation}
In the three mode configurations, with a common phase reference, the extension to the SSRC representation reads
\begin{equation}
\ket{n}_1\ket{m}_2\mapsto
\ket{n}_1\ket{m}_2\ket{N-n-m}_3.
\end{equation}

In both cases, state-norm convergence is guaranteed by convergence of the joint Fock coefficients and vanishing probability weight at large signal occupations, {\it i.e.},
\begin{equation}
\lim_{K\to\infty}\lim_{N\to\infty}
\sum_{n+m>K}|c_{nm}^{(N)}|^2=0,
\end{equation}
where, for the four-mode configuration, we set
$N=\min(N_A,N_B)$.
Equivalently, one can introduce cutoffs $K_N\to\infty$
satisfying $K_N/\sqrt{N}\to0$.
In both cases, arbitrary correlations
between the CV modes can be defined. While the conditions above ensure converge of states, convergence of quadrature moments,
requires the additional conditions established
in the Supplementary   Material \cite{SM}.

Importantly, these conditions do not require
the SSRC states to be strictly supported
within the cutoff subspace.
They only require the probability weight
outside this subspace to vanish in the limit.
Such components may nevertheless contribute
to the expectation values of unbounded
observables, as illustrated in the main text.

\subsection{Illustration of experimental configurations}

\begin{widetext}

\subsection{Summary of separability bounds}

\begin{center}
\renewcommand{\arraystretch}{1.25}
\setlength{\tabcolsep}{18pt}
\begin{tabular}{@{}lcc@{}}
\toprule
& \multicolumn{2}{c}{SSRC configuration} \\
\cmidrule(lr){2-3}
Separability bound
& Three modes, $W_N^{(3)}$
& Four modes, $W_N^{(4)}$ \\
\midrule
\multicolumn{3}{@{}l}{\textit{Particle separability}}\\
Population-dependent
& $2-5s+4s^2$
& $2-4s+4s^2$ \\
Unrestricted minimum
& $7/16$
& $1$ \\
CV limit ($s\to0$)
& $2$
& $2$ \\
\addlinespace[4pt]
\midrule
\multicolumn{3}{@{}l}{\textit{Laboratory separability}}\\
Population-dependent
& ---
& $B_L$ \\
Unrestricted minimum
& ---
& $0$ \\

CV limit ($s\to0$)
& ---
& $2$ \\
\bottomrule
\end{tabular}

\captionof{table}{Summary of the separability bounds for the
three- and four-mode SSRC configurations. The relative
signal population is defined as
$s=\langle\hat n_1+\hat n_2\rangle/
\langle\hat{\mathcal N}\rangle$ in the general case of indefinite particle number in the phase reference.
Population-dependent bounds depend on
mean signal mode occupations, whereas unrestricted minima
hold independently of these populations. Tighter
bounds are obtained by restricting the relative signal
population to $s\leq\epsilon$, with
$\epsilon$ arbitrarily small. In the CV limit ($s\to0$),
all three separability bounds converge to the
conventional CV bound of $2$. The population-dependent
laboratory-separability bound is
$B_L=N^{-1}(
|\langle\hat n_3-\hat n_1\rangle|
+|\langle\hat n_4-\hat n_2\rangle|)$,
with $N=\langle\hat{\mathcal N}\rangle/2$.
Laboratory separability is not defined for the
three-mode configuration, in which the signal modes
share a common phase reference.}
\label{Table}
\end{center}

\end{widetext}

\bibliography{bibViet}

\end{document}